\IfFileExists{revtex4-2.cls}{%
\documentclass[aps,prl,reprint,amsmath,amssymb,superscriptaddress]{revtex4-2}%
}{%
\documentclass[aps,prl,reprint,amsmath,amssymb,superscriptaddress]{revtex4-1}%
}
\usepackage{times,graphicx,bm}
\usepackage{color}
\usepackage{hyperref}
\hypersetup{colorlinks=true,pdfstartview=Fit,linkcolor=blue,citecolor=blue,urlcolor=blue}
\newcommand{\runinheading}[1]{\textit{\color{blue}#1}}
\newcommand{\reviewedit}[1]{#1}
\newcommand{\Tr}{\mathrm{Tr}}
\newcommand{\avg}[1]{\left\langle #1\right\rangle_{\mathbf k}}

\begin{document}
\title{Quantum Geometry of Landauer-B\"uttiker Transport}
\author{Fuming Xu}
\affiliation{College of Physics and Optoelectronic Engineering, Shenzhen University, Shenzhen 518060, China}
\affiliation{Quantum Science Center of Guangdong-Hongkong-Macao Greater Bay Area, Shenzhen 518045, China}
\author{Lei Zhang}
\email{zhanglei@sxu.edu.cn}
\affiliation{State Key Laboratory of Quantum Optics Technologies and Devices,
Institute of Laser Spectroscopy, Shanxi University, Taiyuan 030006, China}
\affiliation{Collaborative Innovation Center of Extreme Optics, Shanxi University, Taiyuan 030006, China}
\author{Jian Wang}
\email{jianwang@hku.hk}
\affiliation{College of Physics and Optoelectronic Engineering, Shenzhen University, Shenzhen 518060, China}
\affiliation{Quantum Science Center of Guangdong-Hongkong-Macao Greater Bay Area, Shenzhen 518045, China}
\affiliation{Department of Physics, The University of Hong Kong, Pokfulam Road, Hong Kong, China}

\begin{abstract}
Quantum geometry underlies many electronic transport phenomena,
yet its role in Landauer-B\"uttiker transport remains elusive.
Here we uncover the quantum-geometric structure of multiterminal conductance and establish its
connection to the conventional quantum geometry
of Bloch electrons.
We show that the full multiterminal conductance matrix is
proportional to a mixed block of the scattering quantum metric.
A spectral decomposition separates the conductance into
contact-potential metric and curvature contributions.
When the full device preserves the magnetic point group of the
crystal in the scattering region,
the Cartesian components of these geometric tensors obey the same symmetry
selection rules as their Bloch counterparts, linking Bloch
geometry to the symmetry of finite-device conductance.
With one
virtual reservoir per unit cell, the bulk probe response recovers
the intraband and interband contributions to the longitudinal
Bloch conductivity at uniform broadening. Varying the reservoir
coupling reweights competing Berry-curvature contributions to the
Hall response. In a four-terminal device, the anomalous Hall
voltage reverses twice in a single coupling sweep at fixed
magnetization and Bloch geometry.
\end{abstract}

\maketitle
\lefthyphenmin=2
\righthyphenmin=3

\runinheading{Introduction.---}
{Quantum geometric tensor of Bloch bands,
comprising quantum metric~\cite{Provost1980} and Berry curvature\cite{Simon1983,Berry1984,Xiao2010},
directly enters electrical transport. Quantum metric
contributes to longitudinal conductivity through interband
coherence~\cite{Mitscherling2020,MitscherlingHolder2022}, while Berry
curvature governs quantized Hall conductance of filled
bands~\cite{TKNN1982} and intrinsic anomalous Hall conductivity of
metals~\cite{Yao2004,Haldane2004,Nagaosa2010}. In a coherent multiterminal conductor,
the Landauer--B\"uttiker formula relates the
zero-temperature linear conductance to transmission probabilities
at the Fermi energy~\cite{Landauer1957,Landauer1970,Buttiker1985,Buttiker1986}.
Despite its connection to the Kubo formula~\cite{Kubo1957,FisherLee1981,BarangerStone1989},
the role of quantum geometry in these probabilities is not transparent.
In adiabatic pumping, scattering-matrix derivatives determine both the
curvature governing charge transfer~\cite{Buttiker1993,Brouwer1998,Avron2000}
and the dissipation~\cite{Avron2001,Cohen2003,Bode2012}. The question
naturally arises: what quantum geometry is encoded in the dc conductance?
}



A second question is how the symmetry of Bloch geometry appears in a multiterminal device.
The bulk conductivity is expressed in Cartesian components, whereas the Landauer-B\"uttiker
conductance matrix is indexed by leads. \reviewedit{In a sixfold-symmetric device with
six equivalent leads, for example, a $60^\circ$ rotation permutes the lead labels rather than acting directly on the $x$ and $y$ components.}
To compare the two descriptions, one must identify the combinations of
terminal voltages and currents that transform as Cartesian vectors.
This raises a third question: even if the contacts preserve the crystal
symmetry, which features of the response are not fixed by Bloch geometry?
In particular, can changing the contact coupling alone reverse the linear Hall voltage?

\reviewedit{To see how quantum geometry enters the conductance, we consider a two-terminal conductor with one spin-resolved channel per lead.} In a perfect channel, an electron incident from the left
emerges in the right-moving state $|R\rangle$. With a scatterer,
the outgoing state is $|\phi_{\rm out}\rangle=r|L\rangle+t|R\rangle$,
where $r$ and $t$ are the amplitudes for reflection and transmission
into orthogonal channels. Unitarity gives the squared quantum
distance from the perfectly transmitted state,
\begin{equation}
 d^2(R,\phi_{\rm out})\equiv
 1-|\langle R|\phi_{\rm out}\rangle|^2
 =1-|t|^2=|r|^2 .
 \label{eq:transmission_distance}
\end{equation}
The Landauer conductance $G=G_0|t|^2$ thus falls below
$G_0=e^2/h$ by $G_0d^2$. In a different setting, Ref.~\cite{WanSun2026} recently
related two-point resistances in a dephased narrow band to the
average Bloch quantum distance at fixed momentum transfer.

{
We adopt the parametrization of the general two-lead scattering matrix given in Ref. ~\cite{Avron2000}:
\[
 S=e^{i\chi}
 \begin{pmatrix}
 -i\sqrt{R}e^{i\alpha}&
 \sqrt{T}e^{i\varphi}\\
 \sqrt{T}e^{-i\varphi}&
 -i\sqrt{R}e^{-i\alpha}
 \end{pmatrix},
\]
where $T=|t|^2$, $R=1-T$, and $\chi$ is the overall phase.
The two reflection phases differ by $2\alpha$ and the two transmission
phases by $2\varphi$. We now use this parametrization to relate the scattering quantum metric to the Landauer conductance.
The quantum metric measures the
infinitesimal squared distance between nearby normalized
scattering matrices. For $u=\alpha,\varphi$,
$\Tr(S^\dagger\partial_uS)=0$, so the diagonal metric elements reduce to
$g_{uu}=\tfrac12\Tr[(\partial_u S^\dagger)(\partial_u S)]$.
We obtain $g_{\alpha\alpha}=R=d^2(R,\phi_{\rm out})$ and
$g_{\varphi\varphi}=T$, giving $G=G_0g_{\varphi\varphi}$.
Thus the conductance lost to reflection measures a finite
quantum distance, whereas the conductance itself measures a component of the scattering quantum metric.
}

In this Letter, we show that a mixed block of the scattering quantum metric
encodes the full Landauer--B\"uttiker conductance matrix, including
its Hall response. The two phase derivatives distinguish the lead whose bias changes the incident occupations from the lead where current is measured.

A spectral decomposition of the mixed scattering metric expresses the symmetric and antisymmetric conductances as weighted sums of the quantum metric and Berry curvature, respectively, defined by orbital-energy shifts under each contact. When the full device preserves the magnetic point group of the crystal in the scattering region, the Cartesian projections of these contact-potential geometric tensors obey the same symmetry selection rules as their Bloch counterparts. Thus a Hall component forbidden in the bulk also vanishes in the projected antisymmetric conductance for any symmetry-preserving contact coupling. In the bulk limit, a periodic array of B\"uttiker probes recovers the intraband and interband contributions to the longitudinal Kubo conductivity at uniform broadening.

The same selection rules do not, however, fix the sign of a symmetry-allowed Hall response. In a coherent device, varying the reservoir coupling changes the relative weights of competing contact-potential Berry-curvature contributions. We derive an energy-weighted curvature sum rule and a sufficient condition for a Hall-voltage reversal. In a four-terminal device, we demonstrate two reversals in a single coupling sweep at fixed magnetization and Bloch geometry.

\runinheading{Quantum geometry of the scattering matrix.---}%
\reviewedit{In an $M$-terminal conductor, $v_b$ denotes the voltage of lead $b$
and $i_a$ denotes the current flowing from lead $a$ into the sample.}
At zero temperature,
$i_a=\sum_b G_{ab}v_b$ in linear response, with
$G_{ab}=G_0(N_a\delta_{ab}-T_{ab})$~\cite{Buttiker1986,Buttiker1988}.
Here $P_a=\sum_{\mu=1}^{N_a}|a\mu\rangle\langle a\mu|$
projects onto the channels of lead $a$. The basis vector
$|a\mu\rangle$ represents its $\mu$th propagating mode
normalized to unit flux, with spin counted explicitly.
The unitary scattering matrix
$S$ at the Fermi energy maps the incoming channels of $b$
onto the outgoing subspace with projector $SP_bS^\dagger$.
Its overlap with lead $a$ gives $T_{ab}=\Tr(P_aSP_bS^\dagger)$,
including reflection for $a=b$.

A perfect wire can mix channels without reflecting any electrons.
To compare entire channel subspaces, we use the squared quantum
distance $d^2(P,Q)=\tfrac12\Tr[(P-Q)^2]$~\cite{Huang2026}.
For projectors onto $|p\rangle$ and $|q\rangle$, this gives
$1-|\langle p|q\rangle|^2$ as in Eq.~(\ref{eq:transmission_distance}).
Expanding the trace yields
\begin{equation}
 \frac{G_{ab}}{G_0}=d^2(P_a,SP_bS^\dagger)-d^2(P_a,P_b).
 \label{eq:dist}
\end{equation}
For two leads with $n$ channels each, the two-terminal
conductance is $G_{\rm 2t}=i_L/(v_L-v_R)=-G_{RL}$.
Since $d^2(P_R,P_L)=n$, the loss is
$nG_0-G_{\rm 2t}=G_0d^2(P_R,SP_LS^\dagger)$ (End Matter).

To generalize the transmission phase $\varphi$, we consider
$S(\boldsymbol\phi)=DSD^\dagger$ with
$D=\sum_a e^{i\phi_a}P_a$. In a fixed channel basis the
amplitudes from $b$ to $a$ acquire a factor
$e^{i(\phi_a-\phi_b)}$. For two leads this shifts
$\varphi$ by $\phi_L-\phi_R$ and leaves reflection unchanged.
We retain both the incident channel $\ell$ and outgoing
channel $j$ of each amplitude in the normalized
state~\cite{Choi1975,Zanardi2001}
\[
 |\Psi\rangle=\frac{1}{\sqrt N}\sum_{j\ell}
 S_{j\ell}(\boldsymbol\phi)
 |j\rangle_{\rm out}\otimes|\ell\rangle_{\rm in},
\]
where $N=\sum_a N_a$. For parameters $u,v$ the quantum
geometric tensor is~\cite{Provost1980,LuWang2010}
\[
 \mathcal Q_{uv}=\langle\partial_u\Psi|
 (1-|\Psi\rangle\langle\Psi|)|\partial_v\Psi\rangle .
\]
Its real part $g_{uv}=\mathrm{Re}\,\mathcal Q_{uv}$ is the
quantum metric. To evaluate it, we use the phase
generator~\cite{Ambichl2017}
\begin{equation}
 \hat Q_a=-iS^\dagger\partial_{\phi_a}S=S^\dagger P_aS-P_a .
 \label{eq:Qa}
\end{equation}
For an incident state, $-\hat Q_a$ measures incoming minus
outgoing flux in lead $a$. Since $\Tr\hat Q_a=0$ and
$\Tr(\hat Q_a\hat Q_b)$ is real by Hermiticity and cyclicity,
$\Omega_{\phi_a\phi_b}=0$ and the tensor reduces to the metric
\begin{equation}
 N g_{\phi_a\phi_b}=\Tr(\hat Q_a\hat Q_b)
 =2N_a\delta_{ab}-T_{ab}-T_{ba}.
 \label{eq:qphase}
\end{equation}
The sum $T_{ab}+T_{ba}$ selects the symmetric conductance
$G^S=(G+G^{\mathsf T})/2$, giving
\begin{equation}
 G^S_{ab}=\tfrac12 NG_0 g_{\phi_a\phi_b}.
 \label{eq:metric}
\end{equation}
Only $M-1$ phase differences enter $DSD^\dagger$.
For two leads with $n$
channels each, $g_{\varphi\varphi}=G_{\rm 2t}/(nG_0)$ reduces
to $T$ for $n=1$.

Equation~(\ref{eq:metric}) fixes the power dissipated by any set
of lead voltages, $\mathbf v^{\mathsf T}G\mathbf v
=\mathbf v^{\mathsf T}G^S\mathbf v$. Magnetization reversal
transposes $G$~\cite{Buttiker1986}, leaving the power unchanged.
\reviewedit{Can the scattering metric also distinguish between transmission $T_{ab}$ from $b$ to $a$ and $T_{ba}$ in the reverse direction?}

The generator in Eq.~(\ref{eq:Qa}) selects the lead $a$ where current is measured, while the bias $v_b$ independently selects the incident channels through $P_b$.
It changes their occupation matrix by
$\delta F(E)=-ef'(E)v_bP_b$, with $f$ the equilibrium Fermi
function. The resulting current is
$\delta i_a=-(e/h)\int dE\,\Tr(\hat Q_a\delta F)$, giving
$G_{ab}/G_0=-\Tr(\hat Q_aP_b)$ at zero temperature.

\reviewedit{To express this trace as a metric, we assign a phase
$e^{-i\eta_b}$ to every column of $S$ corresponding to
incidence from lead $b$.} Since $P_b$ selects precisely
these columns, $S(\eta_b)=S e^{-i\eta_bP_b}$, giving
$\partial_{\eta_b}S=-iSP_b$ and $\hat Q_{\eta_b}=-P_b$.
The voltage changes the occupation, while the derivative
selects the incident channels whose occupation changes.
Since $\Tr\hat Q_a=0$, we obtain
\begin{equation}
G_{ab}
 =G_0 \Tr(\hat Q_a\hat Q_{\eta_b})
 =N G_0 g_{\phi_a\eta_b}.
 \label{eq:mixed}
\end{equation}
For $a\ne b$, $g_{\phi_a\eta_b}=-T_{ab}/N$ singles out
transmission from $b$ to $a$. For $a=b$ it gives
$(N_b-T_{bb})/N$, the probability of entering through $b$
and exiting elsewhere for uniformly sampled inputs. Thus $G/(NG_0)$
is the mixed block of a symmetric metric \reviewedit{[see Sec.~S1 of the Supplemental Material (SM)~\cite{SM}]}.

Metric symmetry interchanges the two derivatives,
$g_{\phi_a\eta_b}=g_{\eta_b\phi_a}$. Interchanging the
leads changes which channels are populated and where current
is measured. The corresponding element is
$g_{\phi_b\eta_a}=G_{ba}/(NG_0)$. In particular,
\[
 G^A_{ab}=\tfrac12 NG_0
 (g_{\phi_a\eta_b}-g_{\phi_b\eta_a}),
\]
where $G^A=(G-G^{\mathsf T})/2$. Thus the Hall response resides
in the difference between two mixed metric components
even though the scattering Berry curvature vanishes.
Equation~(\ref{eq:qphase}) loses this information by adding
the two transmissions.

\runinheading{Spectral decomposition of the scattering quantum metric.---}
Equation~(\ref{eq:mixed}) expresses the conductance in terms of the scattering
metric. To identify which electronic states contribute, we work
at a fixed real energy $E$ and allow the lead self-energies
$\Sigma_a^r(E)=\Lambda_a(E)-i\Gamma_a(E)/2$ to depend on energy.
We set
$H_0(E)=H_C+\sum_a\Lambda_a(E)$, where $H_C$ is the Hamiltonian of
the isolated scattering region.

Denoting $|W_{a\mu}\rangle$ as the eigenvectors of $\Gamma_a(E)$
with positive eigenvalues $\gamma_{a\mu}$, we have
\[
\Gamma_a(E)=\sum_\mu\gamma_{a\mu}
  |W_{a\mu}\rangle\langle W_{a\mu}|,\qquad
\Pi_a=\sum_\mu|W_{a\mu}\rangle\langle W_{a\mu}|.
\]
Thus $\Pi_a$ projects onto the device combinations broadened by
lead $a$. We take these subspaces to be orthogonal for distinct
leads. Their sum is the space $c$ spanned by the eigenvectors of
$\sum_a\Gamma_a(E)$ with nonzero eigenvalues. Its orthogonal
complement $i$ contains the combinations with zero linewidth.
Eliminating $i$ gives an effective Hamiltonian on $c$,
\[
H_{\rm eff}(E)=H_{cc}+H_{ci}(EI_i-H_{ii})^{-1}H_{ic},
\]
where $H_{\mu\nu}$ are the blocks of $H_0(E)$ and $I_i$ is the
identity on $i$ \reviewedit{(See Sec.~S2 of the SM)}.

\reviewedit{In the contact subspace $c$, we write $\Gamma_a(E)=\gamma R_a(E)$
using a positive reference linewidth $\gamma$ and define $R=\sum_aR_a(E)$.} The matrix $R$ is
positive definite on $c$, and orthogonality of the contact subspaces
gives $R^{-1/2}R_aR^{-1/2}=\Pi_a$. We define the rescaled
Hamiltonian on $c$ as
\[
\mathcal H(E)=R^{-1/2}[H_{\rm eff}(E)-EI_c]R^{-1/2},
\]
where $I_c$ is the identity on $c$.

The contact potential $\lambda_a$ is the energy parameter
multiplying $\Pi_a$ in
$\mathcal H(E,\boldsymbol{\lambda})=\mathcal H(E)
+\sum_a\lambda_a\Pi_a$. We vary these parameters at fixed $E$ and
fixed lead self-energies. A shift $\lambda_a\Pi_a$ in the rescaled
Hamiltonian corresponds to a shift
$R^{1/2}(\lambda_a\Pi_a)R^{1/2}=\lambda_aR_a$ in $H_{\rm eff}$.
\reviewedit{Writing $\mathcal H(E)|n\rangle=-\delta_n|n\rangle$ and defining
$\Delta_{nm}=\delta_m-\delta_n$, we obtain from first-order
perturbation theory at $\boldsymbol{\lambda}=0$
$\langle m|\partial_{\lambda_a}n\rangle
=\langle m|\Pi_a|n\rangle/\Delta_{nm}$ for distinct eigenvalues.}
The contribution from $|m\rangle$ to the quantum geometric tensor
of $|n\rangle$ is
\begin{equation}
g_{ab}^{nm}-\frac{i}{2}\Omega_{ab}^{nm}
 =\frac{\langle n|\Pi_a|m\rangle\langle m|\Pi_b|n\rangle}
        {\Delta_{nm}^2}.
\label{eq:contactgeometry}
\end{equation}

With $z_n=(\delta_n+i\gamma/2)^{-1}$, the transmission expansion
gives (End Matter)
\begin{equation}
\frac{G_{ab}}{G_0}
 =\sum_{n<m}W_{nm}
   \left(g_{ab}^{nm}
         -\frac{\gamma}{2\Delta_{nm}}\Omega_{ab}^{nm}\right),
\label{eq:geometricconductance}
\end{equation}
where $W_{nm}=\gamma^2\Delta_{nm}^4|z_nz_m|^2$. The
contact-potential metric and curvature give the symmetric and
antisymmetric parts of the conductance, respectively.
Equations~(\ref{eq:contactgeometry}) and
(\ref{eq:geometricconductance}) apply at fixed energy to
energy-dependent leads with disjoint contact subspaces.
Section~S2 \reviewedit{of the SM} treats degenerate levels and gives the channel-space
decomposition for overlapping contact subspaces.

The indices $a,b$ in Eqs.~(\ref{eq:contactgeometry}) and
(\ref{eq:geometricconductance}) label contacts. \reviewedit{To express the conductance in Cartesian coordinates,
we introduce a matrix $C=(C_x,C_y)$ that selects the combinations of terminal
voltages transforming as an in-plane Cartesian vector under the device
symmetry.} The projected conductance is $C^{\mathsf T}GC$, and
the same projection gives the Cartesian contact-potential tensors
$C^{\mathsf T}g^{nm}C$ and $C^{\mathsf T}\Omega^{nm}C$.
When the full device, including its contacts, preserves the
magnetic point group of the scattering region, these tensors
obey the same selection rules as their Bloch counterparts
(Sec.~S5). Equation~(\ref{eq:geometricconductance}) thus connects the symmetry constraints on finite-device conductance to those on bulk conductivity without equating the two responses.

For the applications below, we take uniform wide-band contacts,
$\Gamma_a(E)=\gamma\Pi_a$ and $\Lambda_a(E)=0$. Then $R=I_c$
and $\mathcal H(E)=H_{\rm eff}(E)-EI_c$. The detunings reduce to
$\delta_n=E-\varepsilon_n$, where $\varepsilon_n$ are the
eigenvalues of $H_{\rm eff}(E)$, and $\lambda_a$ shifts the
orbital energies under lead $a$ uniformly.

\runinheading{From a finite conductor to Bloch geometry.---}%
To recover the longitudinal Kubo response, we attach one
reservoir per unit cell, with one channel per orbital. We take
uniform wide-band coupling,
$\Sigma_{\mathbf R}^r=-i\gamma\Pi_{\mathbf R}/2$, where
$\Pi_{\mathbf R}$ projects onto the orbitals in cell $\mathbf R$.
The reservoirs in the two end columns serve as source and drain.
The interior reservoirs are floating B\"uttiker probes that
reinject electrons incoherently at zero net current.
Before eliminating the floating voltages, Eq.~(\ref{eq:metric}) gives the
dissipated power for any trial voltages $v_{\mathbf R}$,
\[
 \mathbf v^{\mathsf T}G\mathbf v
 =\tfrac12 G_0 \sum_{\mathbf R,\mathbf R'}
 T_{\mathbf R\mathbf R'}(v_{\mathbf R}-v_{\mathbf R'})^2 .
\]
We show in Sec.~S3 that for a linear voltage
profile the coefficient of the squared voltage gradient in the dissipated power per cell
equals a real-space Kubo trace for uniform linewidth.
The actual probe voltages follow from $i_{\mathbf R}=0$
at each floating probe (Sec.~S7).

For two cells $\mathbf R$ and $\mathbf R'$ far from the ends
of a long clean sample at fixed $\gamma>0$, the transmission
approaches the bulk form
$T_{\mathbf R,\mathbf R'}\simeq T_{\rm bulk}(\mathbf R-\mathbf R')$. Fourier transforming the resulting bulk probe conductance matrix gives
$i_{\mathbf q}=G_0\mathcal L(\mathbf q)v_{\mathbf q}$.
Its symmetric part is (Sec.~S3)
\begin{equation}
 \mathcal L^S(\mathbf q)
 =\tfrac12\avg{\Tr[(\Delta_{\mathbf q}S)^\dagger\Delta_{\mathbf q}S]},
 \label{eq:modeconductance}
\end{equation}
where $\Delta_{\mathbf q}S=S(\mathbf k+\mathbf q)-S(\mathbf k)$.
Here $\mathbf q$ describes the voltage variation and
$\langle\cdots\rangle_{\mathbf k}$ averages over electronic
crystal momenta in the Brillouin zone.

Every orbital is coupled to a reservoir, so $c$ is the full
device space. In the bulk, the uniform wide-band linewidth
gives $\mathcal H(\mathbf k)=H(\mathbf k)-E_F I_{\rm orb}$,
where $I_{\rm orb}$ is the identity in the cell orbital space.
Consequently, $S(\mathbf k)=I_{\rm orb}-i\gamma G^r(\mathbf k)$
shares the eigenstates of the Bloch Hamiltonian. Writing
$S(\mathbf k)=\sum_n s_nP_n$, with
$P_n=|u_n\rangle\langle u_n|$ and
$s_n=e^{i\theta_n}=(E_F-\varepsilon_n-i\gamma/2)/
(E_F-\varepsilon_n+i\gamma/2)$, we expand
$\mathcal L^S(\mathbf q)=K_{ij}q_iq_j+O(q^4)$ and obtain
(Sec.~S3)
\begin{equation}
K_{ij}=\left\langle
\frac12\sum_n\partial_i\theta_n\partial_j\theta_n
+\sum_{n<m}|s_n-s_m|^2g_{ij}^{nm}
\right\rangle_{\mathbf k},
\label{eq:Kmetric}
\end{equation}
where $\partial_i=\partial/\partial k_i$ and
$g_{ij}^{nm}={\rm Re}
\langle\partial_i u_n|u_m\rangle
\langle u_m|\partial_j u_n\rangle$.
The first term depends only on the dispersion through the
eigenphases. The second measures the Bloch quantum metric.

\begin{figure}[t]
\includegraphics[width=\columnwidth]{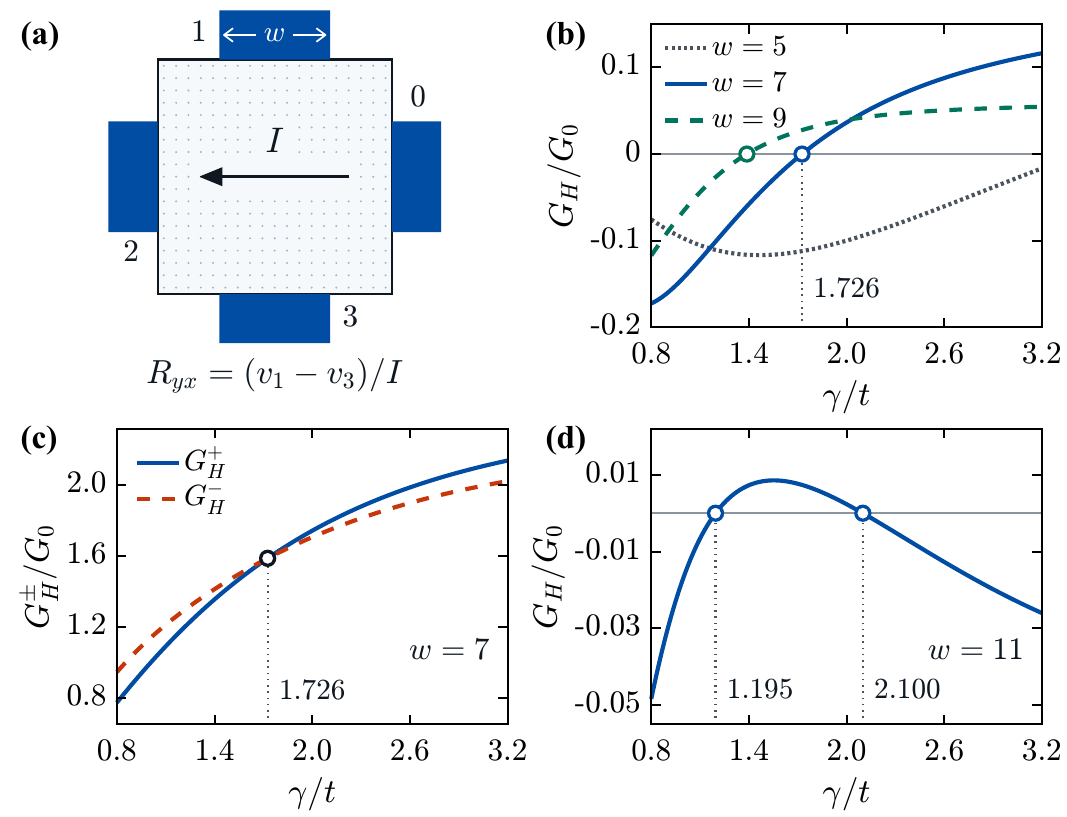}
\caption{Contact control of the Hall response at $E_F=1.10t$.
(a) Four-terminal device with leads of width $w$.
(b) Hall conductance $G_H$ of the clean device for $s=+1$ and
$w=5,7,9$. (c) Magnitudes of the positive and negative contributions
$G_H^+$ and $G_H^-$ for $w=7$. They cross at $\gamma_c\simeq1.726t$,
where $G_H=G_H^+-G_H^-=0$. (d) Two Hall reversals for $w=11$,
at $\gamma\simeq1.195t$ and $2.100t$ in a single coupling sweep.
Open circles in (b)--(d) mark Hall zeros.}
\label{fig:contacts}
\end{figure}

The spectral function $A_n=-{\rm Im}G_n^r(E_F)/\pi$ gives
$\partial_i\theta_n=-2\pi A_n\partial_i\varepsilon_n$ and
$|s_n-s_m|^2=4\pi^2(\varepsilon_n-\varepsilon_m)^2 A_nA_m$.
Defining $v_{nm}^x=\langle u_n|\partial_xH|u_m\rangle/\hbar$ and setting
the unit-cell area to unity, we obtain
\begin{equation}
G_0K_{xx}=\pi e^2\hbar
\left\langle\sum_{nm}
|v_{nm}^x|^2A_n(E_F)A_m(E_F)
\right\rangle_{\mathbf k}.
\label{eq:Kubo}
\end{equation}
\begingroup\looseness=-1\spaceskip=.24em plus .12em minus .10em\thickmuskip=3mu\medmuskip=3mu\thinmuskip=2mu\relax The diagonal and off-diagonal velocity terms are precisely the intraband
and symmetric interband Kubo conductivities at constant
broadening~\cite{Mitscherling2020,MitscherlingHolder2022}. For a regular
Fermi surface with separated bands, $A_n^2\sim
\delta(E_F-\varepsilon_n)/(\pi\gamma)$ under integration. Taking the bulk
and long-wavelength limits first gives the intraband Drude term
$G_0K_{xx}^{\rm intra}\simeq D_{xx}\hbar/\gamma$,
\reviewedit{where $D_{xx}=e^2\langle\sum_n |v_{nn}^x|^2\allowbreak
\delta(E_F-\varepsilon_n)\rangle_{\mathbf k}$.}

For an isolated narrow band at resonance with
$W_{\rm band}\ll\gamma\ll\Delta_{\rm gap}$, $S\simeq1-2P$.
Equation~(\ref{eq:modeconductance}) then gives
$\mathcal L^S(\mathbf q)\simeq
4\avg{1-\Tr[P(\mathbf k+\mathbf q)P(\mathbf k)]}$ for a rank-one $P$,
recovering the finite-momentum Bloch quantum distance of Wan and
Sun~\cite{WanSun2026}. As $\mathbf q\to0$, $K_{ij}\simeq4\avg{g_{ij}}$,
where $g_{ij}$ is the quantum metric of the resonant band.


\runinheading{Contact control of the anomalous Hall response.---}%
We model a simultaneous sweep of four tunnel-barrier gates
by varying the common wide-band linewidth $\gamma$ of the
four physical leads at fixed $E_F$, sample Hamiltonian, and
contact geometry. Any gate-induced shift of the sample
potential is assumed negligible or compensated by a separate
gate. The sweep reweights fixed contact-potential curvature
contributions.
On a square lattice of unit spacing we take
\begin{align}
H_s(\mathbf k)={}&-(\cos k_x+\cos k_y)\sigma_0
 +(m^2-p^2)\sigma_z \nonumber\\
 &+2m(p_x\sigma_x+sp_y\sigma_y),
\label{eq:magmodel}
\end{align}
where $p_i=\sin k_i$, $p^2=p_x^2+p_y^2$, $m=1.5$, and
$s=\pm1$ labels the magnetization. The energy unit is $t$.
The Pauli matrices act on the orbitals.
With $B_{\mathbf k}=m^2+p^2$, the upper band has
$\Omega^+_{xy}=-2sm^2\cos k_x\cos k_y/B_{\mathbf k}^2$.
At $E_F=1.10t$, the pocket lies within $|k_x|,|k_y|<\pi/2$
and the filled lower band has zero Chern number. The intrinsic
Hall conductivity remains $0.1942sG_0$ throughout the sweep.
The control $H_{\rm ctrl}=-(\cos k_x+\cos k_y)\sigma_0+
B_{\mathbf k}\sigma_z$ has the same dispersions and Drude
weight but constant Bloch eigenvectors and zero Hall response
(Sec.~S4).

We first check the bulk limit with virtual probes. For
$H_s$ and $H_{\rm ctrl}$, the intraband terms in
Eq.~(\ref{eq:Kmetric}) coincide. With the interior probe
currents set to zero, the difference in longitudinal
conductivities extracted from the resistance of finite
strips is $0.0993G_0$ at $\gamma=0.8t$, equal to
the Bloch metric contribution (Sec.~S7).
For $\reviewedit{H_{\rm ctrl}}$, the conductivity is $0.9276G_0$, equal to \reviewedit{the} Bloch intraband contribution.

For the coherent Hall calculation, we remove the virtual probes and retain only the four physical leads. Each lead
couples to both orbitals on the middle $w$ sites of one
edge of the $19\times19$ square shown in
Fig.~\ref{fig:contacts}(a). For this fourfold-symmetric device, the Cartesian projection introduced above is
\[
 C_x=(1,0,-1,0)^{\mathsf T}/\sqrt2,\quad
 C_y=(0,1,0,-1)^{\mathsf T}/\sqrt2 .
\]
We denote the $xx$ and $xy$ elements of $C^{\mathsf T}GC$
by $G_L$ and $G_H$.
For $i_0=-i_2=I$ and floating transverse leads ($i_1=i_3=0$),
the measured Hall resistance is $R_{yx}=(v_1-v_3)/I$.
Fourfold symmetry of the clean device gives (Sec.~S5)
\begin{equation}
 \frac{G_H}{G_0}=T_{10}-T_{30},\qquad
 R_{yx}=\frac{2G_H}{G_L^2+G_H^2}.
 \label{eq:HallR}
\end{equation}
For $s=+1$ and $w=7$, the Hall voltage reverses at
$\gamma_c\simeq1.726t$ [Fig.~\ref{fig:contacts}(b)]. By Eq.~(\ref{eq:mixed}),
$G_H/G_0=N(g_{\phi_3\eta_0}-g_{\phi_1\eta_0})$, so the two mixed
metric components exchange order at the crossing.

\runinheading{A spectral sum rule for Hall reversal.---}%
At fixed contact geometry and $E_F$, the Cartesian projection
of $G^A$ in Eq.~(\ref{eq:geometricconductance}) gives
\begin{align}
 G_H&=G_0 \sum_{n<m} b_{nm}F_{nm}(\gamma),\nonumber\\
 F_{nm}(\gamma)&=\frac{\gamma^3}
 {(\delta_n^2+\gamma^2/4)(\delta_m^2+\gamma^2/4)}.
 \label{eq:contactweight}
\end{align}
Here $-\delta_n$ are the eigenvalues of $\mathcal H(E_F)$ and
$b_{nm}=-\Delta_{nm}^3\widetilde{\Omega}_{xy}^{nm}/2$, where
$\widetilde{\Omega}_{xy}^{nm}=\sum_{ab}C_{ax}C_{by}\Omega_{ab}^{nm}$.
As $\gamma$ changes, $b_{nm}$ is fixed and only the weights $F_{nm}(\gamma)$ vary.
For disjoint contacts, $X=\sum_a C_{ax}\Pi_a$ and
$Y=\sum_a C_{ay}\Pi_a$ commute. \reviewedit{Completeness then yields the sum rule (see End Matter)}
\begin{equation}
 \sum_{n<m} b_{nm}
 =\frac{1}{2i}\Tr\!\left(\mathcal H(E_F)[X,Y]\right)=0 .
 \label{eq:sumrule}
\end{equation}
Equation~(\ref{eq:sumrule}) holds at fixed energy beyond the wide-band limit.
The reversal criterion below also applies to energy-dependent
leads for sweeps of the common linewidth scale $\gamma$ at fixed
$R_a(E_F)$ and $\mathcal H(E_F)$.
The two curves in Fig.~\ref{fig:contacts}(c) are
$G_H^\pm=G_0\sum_{\pm b_{nm}>0}|b_{nm}|F_{nm}(\gamma)$, with
$G_H=G_H^+-G_H^-$. They cross at $\gamma_c\simeq1.726t$, where
both equal $1.588G_0$.

Away from resonance, the spectral moments $A$ and $B$ determine
the signs of $G_H$ at weak and strong coupling, respectively
[Eq.~(\ref{eq16}), End Matter]. Thus $AB<0$ guarantees an odd number of
Hall reversals over $0<\gamma<\infty$.

\runinheading{Double Hall reversal.---}For $w=11$, $G_H$ crosses zero
twice in the sweep $0.8t\leq\gamma\leq3.2t$, at
$\gamma\simeq1.195t$ and $2.100t$ [Fig.~\ref{fig:contacts}(d)]. By Eq.~(\ref{eq:HallR}), both
crossings reverse the Hall voltage at fixed magnetization and
Bloch geometry. The Hall conductance has the same sign at both ends of
this finite sweep, so comparing those endpoints does not reveal either reversal.
For all four widths, $A<0$ and $B>0$(Sec.~S6).
The wide-band model gives a third zero for $w=11$
near $\gamma=63.38t$ (Sec.~S5), consistent with the odd number
of reversals over the full positive coupling range.

\runinheading{Conclusion.---}%
A mixed block of the scattering quantum metric encodes the full Landauer-B\"uttiker conductance matrix, including its antisymmetric part. When the full device preserves the crystal's magnetic point group, the Cartesian projections of the contact-potential metric and Berry curvature obey the same selection rules as their Bloch counterparts. In the bulk limit, periodic B\"uttiker probes recover the intraband and interband terms of the longitudinal Kubo conductivity at uniform broadening. Symmetry constrains which Hall components are allowed, but not their sign. Varying the contact coupling reweights competing Berry-curvature contributions and produces two Hall-voltage reversals in a single sweep at fixed magnetization and Bloch geometry.

\begin{acknowledgments}
We acknowledge support from the National Natural Science Foundation of China
(Grants No.~12674063, No.~12574054, and No.~12474047).
\end{acknowledgments}

\onecolumngrid
\vspace{5pt}
\noindent\makebox[\textwidth][c]{\rule{72pt}{0.4pt}}\par
\twocolumngrid
\begingroup
\renewcommand{\bibsection}{}

\endgroup

\onecolumngrid
\section*{End Matter}
\twocolumngrid

\begin{figure}[b]
\centering
\includegraphics[width=\columnwidth]{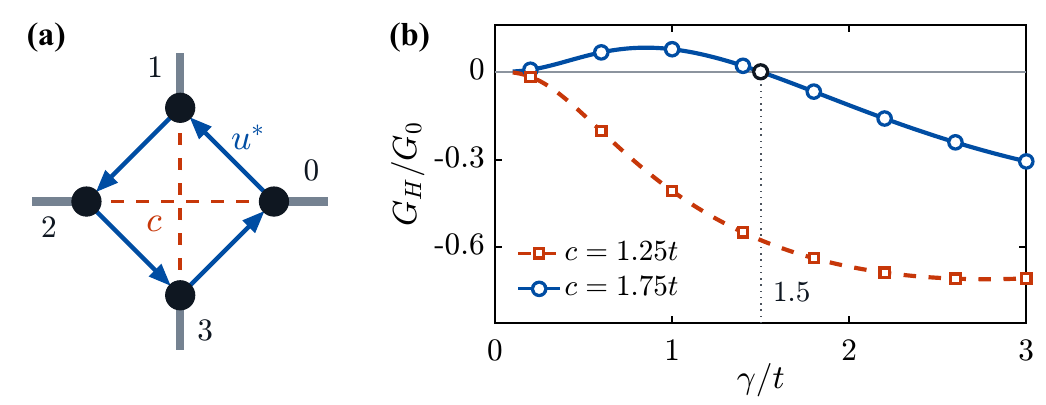}
\caption{Minimal four-terminal model for Hall reversal.
(a) Four sites, each coupled to a single-channel lead with linewidth
$\gamma$. Hopping along the solid arrows is $u^*$, and hopping in the
reverse direction is $u=(-a+ib)/2$. Dashed bonds have real hopping $c$.
(b) Hall conductance $G_H/G_0$ versus the coupling $\gamma$ at $E_F=0$,
with $a=t$ and $b=2t$. Lines show Eq.~(\ref{eq18}), and symbols show
direct Green-function calculations. For $c=1.75t$, $G_H$ changes sign
at $\gamma_c=1.5t$. For $c=1.25t$, $G_H$ stays negative for $\gamma>0$.}
\label{fig:ring}
\end{figure}

\runinheading{Quantum distance for several channels.---}
The outgoing states for incidence from lead $b$ span the
subspace with projector $\widetilde P_b=SP_b^{\rm in}S^\dagger$.
Since $T_{ab}=\operatorname{Tr}(P_a^{\rm out}\widetilde P_b)$,
the two distances in Eq.~(\ref{eq:dist}) are
\[
\begin{aligned}
d^2(P_a^{\rm out},\widetilde P_b)
 &=\tfrac12(N_a+N_b)-T_{ab},\\
d^2(P_a^{\rm out},P_b^{\rm out})
 &=\tfrac12(N_a+N_b)-N_a\delta_{ab}.
\end{aligned}
\]
\reviewedit{For two leads with $n$ channels each, the transmission block $t$ has
singular values $\sqrt{\tau_j}$ and corresponding incoming and outgoing
singular vectors $|L_j\rangle$ and $|R_j\rangle$.
We then obtain}
\[
\begin{aligned}
d^2(P_R,SP_LS^\dagger)
 &=n-\operatorname{Tr}(t^\dagger t)\\
 &=\sum_j(1-\tau_j)
 =\sum_j d^2(R_j,SL_j).
\end{aligned}
\]
This recovers Eq.~(\ref{eq:transmission_distance}) channel by channel, including when
scattering mixes the original lead modes.

\runinheading{Two phase derivatives of one scattering matrix.---}
The normalized scattering states have overlap
$\langle\Psi(S)|\Psi(S')\rangle=\operatorname{Tr}(S^\dagger S')/N$.
\reviewedit{For a real parameter $u$, we define the generator $\widehat Q_u=-iS^\dagger\partial_u S$.}
Using $\partial_u S=iS\widehat Q_u$ in the projected overlap gives
\[
\reviewedit{\mathcal Q_{uv}}=\frac{\operatorname{Tr}(\widehat Q_u\widehat Q_v)}{N}
 -\frac{\operatorname{Tr}\widehat Q_u\,\operatorname{Tr}\widehat Q_v}{N^2}.
\]
Both terms are real because the generators are Hermitian.
For $S(\boldsymbol\phi,\boldsymbol\eta)
=D(\boldsymbol\phi)SD^\dagger(\boldsymbol\phi+\boldsymbol\eta)$,
the derivatives at the origin are
$\partial_{\phi_a}S=i(P_aS-SP_a)$ and
$\partial_{\eta_b}S=-iSP_b$. Hence
\[
\begin{aligned}
N g_{\phi_a\phi_b}
 &=2N_a\delta_{ab}-T_{ab}-T_{ba},\\
N g_{\phi_a\eta_b}
 &=N_a\delta_{ab}-T_{ab}.
\end{aligned}
\]
The symmetric and antisymmetric parts of the mixed block
give $G^S$ and $G^A$ after multiplication by $NG_0$.
Phase-independent rotations within each lead conjugate the
generators and preserve their traces. The identities
$\sum_a\widehat Q_a=0$ and $\sum_bP_b=I$ give the column and row
sums of Eq.~(\ref{eq:mixed}), respectively.

\runinheading{From lead modes to contact orbitals.---}
The labels $|a\mu\rangle$ denote asymptotic propagating modes
normalized to unit flux. The surface resolvent $g_a^r$ and
coupling $V_{Ca}$ give $\Sigma_a^r=V_{Ca}g_a^rV_{Ca}^\dagger$.
\reviewedit{With $\Gamma_a=W_aW_a^\dagger$, the singular-value
decomposition of $W_a$ gives}
\[
W_a=\sum_\nu\sqrt{\gamma_{a\nu}}\,
 |W_{a\nu}\rangle\langle\chi_{a\nu}|,\qquad
|\chi_{a\nu}\rangle=\sum_\mu U^a_{\mu\nu}|a\mu\rangle .
\]
Here $\gamma_{a\nu}>0$ and $|W_{a\nu}\rangle$ are the positive
eigenvalues and corresponding device eigenvectors of $\Gamma_a$.
These device eigenvectors span the subspace onto which $\Pi_a$
projects. The channel projector $P_a$ includes the coupled
combinations $|\chi_{a\nu}\rangle$ and any uncoupled lead modes.

\runinheading{Derivation of the spectral decomposition.---}
At fixed $E$, the Green function on the contact space $c$ and
its rescaled form are
\[
\begin{aligned}
G_c^r&=[EI_c-H_{\rm eff}(E)+i\gamma R/2]^{-1},\\
\widetilde G^r&=R^{1/2}G_c^rR^{1/2}
               =[-\mathcal H(E)+i\gamma I_c/2]^{-1}.
\end{aligned}
\]
For distinct leads, $R^{-1/2}R_aR^{-1/2}=\Pi_a$ gives
\[
\begin{aligned}
T_{ab}
 &=\operatorname{Tr}(\Gamma_aG_c^r\Gamma_bG_c^a)\\
 &=\gamma^2\operatorname{Tr}(\Pi_a\widetilde G^r
                                  \Pi_b\widetilde G^a)\\
 &=\gamma^2\sum_{nm}z_mz_n^*M_{ab}^{nm},
\end{aligned}
\]
where $\widetilde G^a=(\widetilde G^r)^\dagger$,
$z_n=(\delta_n+i\gamma/2)^{-1}$, and
$M_{ab}^{nm}=\langle n|\Pi_a|m\rangle\langle m|\Pi_b|n\rangle$.
For $a\ne b$, completeness gives
$\sum_m M_{ab}^{nm}=\langle n|\Pi_a\Pi_b|n\rangle=0$.
Grouping the two orderings of each pair gives
\[
\begin{aligned}
\frac{G^S_{ab}}{G_0}
 &=\gamma^2\sum_{n<m}|z_n-z_m|^2
                  \operatorname{Re}M_{ab}^{nm},\\
\frac{G^A_{ab}}{G_0}
 &=2\gamma^2\sum_{n<m}\operatorname{Im}(z_mz_n^*)
                  \operatorname{Im}M_{ab}^{nm}.
\end{aligned}
\]
Using $|z_n-z_m|^2=\Delta_{nm}^2|z_nz_m|^2$ and
$2\operatorname{Im}(z_mz_n^*)=\gamma\Delta_{nm}|z_nz_m|^2$
with Eq.~(\ref{eq:contactgeometry}) yields
Eq.~(\ref{eq:geometricconductance}). Current conservation
gives the diagonal entries through
$G_{bb}=-\sum_{a\ne b}G_{ab}$. Each pair satisfies this relation
because $\sum_a\langle n|\Pi_a|m\rangle=0$ for $n\ne m$.

\runinheading{Sufficient condition for Hall reversal.---}
For a sweep of $\gamma$ at fixed $E_F$, linewidth profiles
$R_a(E_F)$, and rescaled Hamiltonian $\mathcal H(E_F)$,
the detunings $\delta_n$ and coefficients $b_{nm}$ in Eq.~(\ref{eq:contactweight})
are fixed. \reviewedit{Away from resonance ($\delta_n\ne0$ for all $n$),
we define the spectral moments}
\begin{equation}
 A=\sum_{n<m}\frac{b_{nm}}{\delta_n^2\delta_m^2},
 \qquad
 B=-\sum_{n<m}b_{nm}(\delta_n^2+\delta_m^2).\label{eq16}
\end{equation}
Expanding Eq.~(\ref{eq:contactweight}) and using the sum rule in Eq.~(\ref{eq:sumrule}) gives
$G_H/G_0=A\gamma^3+O(\gamma^5)$ as $\gamma\to0^+$ and
$G_H/G_0=64B/\gamma^3+O(\gamma^{-5})$ as $\gamma\to\infty$
(Sec.~S6). For nonzero $A$ and $B$, the signs in the two
limits are therefore $\operatorname{sgn}A$ and
$\operatorname{sgn}B$. \reviewedit{The continuity of $G_H(\gamma)$ for
$\gamma>0$ implies $(-1)^{N_{\rm rev}}=\operatorname{sgn}(AB)$, where
$N_{\rm rev}$ is the number of Hall reversals. Hence, $AB<0$ guarantees
at least one reversal.}

\runinheading{Spectral sum rule.---}
\reviewedit{We consider a Hamiltonian $H=\sum_{n=1}^{r}e_n\mathcal P_n$
with $r$ distinct eigenvalues, where $\mathcal P_n$ projects onto the
eigenspace of $e_n$.} \reviewedit{For Hermitian vertices $X$ and $Y$, we define
$J_{nm}=\operatorname{Im}\operatorname{Tr}(\mathcal P_n X\mathcal P_m Y)$.}
Then $J_{mn}=-J_{nm}$ and
$\sum_m J_{nm}=\operatorname{Tr}(\mathcal P_n[X,Y])/(2i)$.
For any real $f_n=f(e_n)$, it follows that
\begin{equation}
\sum_{n<m}(f_n-f_m)J_{nm}
 =\frac{1}{2i}\operatorname{Tr}\!\left(f(H)[X,Y]\right).
\end{equation}
Taking $H=\mathcal H(E_F)$ gives $e_n=-\delta_n$ and
$J_{nm}=-\Delta_{nm}^2\widetilde\Omega_{xy}^{nm}/2$.
For disjoint contacts, $[X,Y]=0$ gives
$\sum_{m\ne n}\Delta_{nm}^2\widetilde\Omega_{xy}^{nm}=0$.
Taking $f_n=e_n$ gives Eq.~(\ref{eq:sumrule}), since
$(e_n-e_m)J_{nm}=b_{nm}$.

The sum rule holds at each energy for the corresponding
$\mathcal H(E)$. Applying the reversal criterion to a sweep of
$\gamma$ at fixed $E_F$ requires fixed linewidth profiles
$R_a(E_F)$ and fixed $\mathcal H(E_F)$.
For Bloch vertices the commutator can be finite. For example,
$\partial_{k_x}H$ and $\partial_{k_y}H$ have commutator
$2iv^2\sigma_z$ for $H=v(k_x\sigma_x+k_y\sigma_y)+m\sigma_z$.

\runinheading{Bound on the number of reversals.---}
\reviewedit{For fixed real vectors $C_x$ and $C_y$, we define
$H_A=C_x^{\mathsf T}G^AC_y/G_0$ and $x=\gamma^2/4$.}
Combining the denominators in Eq.~(\ref{eq:contactweight}) gives
\[
\begin{aligned}
H_A&=\frac{\gamma^3P(x)}
               {\prod_{\ell=1}^{r}(\delta_\ell^2+x)},\\
P(x)&=\sum_{n<m}b_{nm}\prod_{\ell\ne n,m}(\delta_\ell^2+x).
\end{aligned}
\]
The response vanishes for $r\leq2$. For $r\geq3$, the
coefficient of $x^{r-2}$ vanishes by Eq.~(\ref{eq:sumrule}). For a nonzero
response, $P(x)$ therefore has at most $r-3$ positive roots.
Roots of odd multiplicity reverse the sign. Equation~(\ref{eq:HallR})
gives the same bound for the clean Hall voltage. With broken
fourfold symmetry, the floating voltages are obtained from the
full terminal conductance matrix (Sec.~S5).


\runinheading{Minimal four-terminal example.---}
Four distinct energies suffice for a reversal. We couple one
single-channel lead to each of four sites in cyclic order
[Fig.~\ref{fig:ring}(a)], with $\Gamma_j=\gamma|j\rangle\langle j|$.
\reviewedit{We consider the four-site Hamiltonian}
\[
H_4=
\begin{pmatrix}
0&u&c&u^*\\
u^*&0&u&c\\
c&u^*&0&u\\
u&c&u^*&0
\end{pmatrix},
\qquad u=(-a+ib)/2 ,
\]
\reviewedit{where $a,b,c$ are real. At $E_F=0$, the Fourier modes}
$e^{i\pi j\ell/2}/2$ have energies
$(\varepsilon_0,\varepsilon_1,\varepsilon_2,\varepsilon_3)
=(c-a,-c-b,c+a,-c+b)$ and scattering eigenvalues
$s_\ell=(-\varepsilon_\ell-i\gamma/2)/
(-\varepsilon_\ell+i\gamma/2)$. With $p=s_0-s_2$ and $q=s_1-s_3$,
$S_{10}=(p+iq)/4$ and $S_{30}=(p-iq)/4$. Thus
$T_{10}-T_{30}=\operatorname{Im}(pq^*)/4$, which yields
\begin{equation}
\frac{G_H}{G_0}
=\frac{2abc\,\gamma^3
 [c^2-(a^2+b^2)/2-\gamma^2/4]}
 {\prod_{\ell=0}^{3}(\varepsilon_\ell^2+\gamma^2/4)} .\label{eq18}
\end{equation}
For $abc\ne0$, a reversal occurs if and only if
$c^2>(a^2+b^2)/2$, at
$\gamma_c=2\sqrt{c^2-(a^2+b^2)/2}$.
For $a=t$, $b=2t$, and $c=1.75t$, the zero at $\gamma_c=1.5t$
is simple. At $c=1.25t$, the same contact projectors satisfy
the sum rule and $G_H$ stays negative [Fig.~\ref{fig:ring}(b)].

\end{document}